\documentclass[11pt]{article}
\usepackage[T1]{fontenc}
\usepackage[utf8]{inputenc}
\usepackage{lmodern}
\usepackage[margin=1in]{geometry}
\usepackage{amsmath,amssymb,graphicx,booktabs,microtype}
\usepackage[font=small,labelfont=bf]{caption}
\usepackage[round,authoryear]{natbib}
\usepackage[colorlinks=true,allcolors=blue]{hyperref}
\newcommand{\rh}{r_h}
\newcommand{\Rg}{R_{\rm gal}}
\newcommand{\Gh}{\Gamma_h}
\newcommand{\ergs}{{\rm erg\,s^{-1}}}
\newcommand{\arcsec}{\ensuremath{''}}
\newcommand{\doi}[1]{\href{https://doi.org/#1}{doi:#1}}
\title{\bfseries Why Inner Globular Clusters Host More X-Ray Binaries}
\author{Sayantan Bhattacharya\thanks{\href{mailto:sayantan.bhattacharya@tifr.res.in}{sayantan.bhattacharya@tifr.res.in}; ORCID: \href{https://orcid.org/0000-0001-8572-8241}{0000-0001-8572-8241}} \and Sudip Bhattacharyya\thanks{\href{mailto:sudip@tifr.res.in}{sudip@tifr.res.in}; ORCID: \href{https://orcid.org/0000-0002-6351-5808}{0000-0002-6351-5808}}}
\date{\small Department of Astronomy and Astrophysics, Tata Institute of Fundamental Research,\\ 1 Homi Bhabha Road, Colaba, Mumbai 400005, India}

\begin{document}
\maketitle

\begin{abstract}
\noindent Low-mass X-ray binaries (LMXBs) form efficiently in globular clusters (GCs) through close stellar encounters. Some studies found that GCs near the center of their galaxy host more LMXBs, while others found little or no dependence on position. This debate, now two decades old, matters because it asks whether the host galaxy can influence these binaries directly. Inner GCs are also more compact, however, which raises their stellar encounter rate and could by itself explain an excess of LMXBs. Our aim is to determine which is the cause, position or size. We measured the X-ray emission of 3999 GCs in 17 galaxies of the Virgo and Fornax galaxy clusters with \textit{Chandra}, and used new GC sizes (half-light radii) from \textit{Hubble} images. We first compared GCs of the same optical luminosity and color, which trace GC mass and metallicity. Those at a projected distance of 1\,kpc from the galaxy center host about twice as many LMXBs as those at 10\,kpc. When we also compared GCs of the same half-light radius, this radial trend disappeared on average, although luminous and faint GCs differ at the $3\sigma$ level. The number of LMXBs increases with the stellar encounter rate, estimated from GC mass and half-light radius. For the average GC, this resolves the debate: inner GCs do host more LMXBs, but because they are more compact, not because of their position. The host galaxy therefore influences the LMXB population of its GCs mainly by setting their sizes.

\medskip
\noindent\textbf{Keywords:} low-mass X-ray binaries; globular clusters; early-type galaxies; stellar dynamics; Virgo cluster; Fornax cluster
\end{abstract}

\section{Introduction} \label{sec:intro}

Per unit stellar mass, globular clusters (GCs) contain far more low-mass X-ray binaries (LMXBs) than the rest of a galaxy \citep{Clark1975,Fabbiano2006}. The reason is dynamical. In a dense GC, neutron stars and black holes acquire companions in close encounters with other stars \citep{Verbunt1987}, as simulations also show \citep{Kremer2018,Ye2019}. In the Milky Way, the number of X-ray sources in a GC follows the rate of these encounters \citep{Pooley2003}.

In early-type galaxies, where thousands of GCs can be studied at once, three properties of a GC are known to matter. Massive GCs host more LMXBs, and so do red, metal-rich ones \citep{Kundu2002,Jordan2004,Kundu2007,Kim2013}. Compact GCs also host more \citep{Jordan2007b,Sivakoff2007,Peacock2009}.

Whether the position of the GC in its galaxy also matters is less clear. \citet{Kim2006} found that GCs near galaxy centers host more LMXBs, and suggested that inner GCs are more compact, but had no sizes to test this. \citet{Kundu2007} found no separate effect of radius, and \citet{Sivakoff2007} at most a weak one. \citet{Riccio2022} found a decline with radius for red GCs in Fornax. In M31, both the collision rate and the distance from the center appear to play a role \citep{Agar2013}.

The answer matters for the physics. If radius has its own effect, the host galaxy acts on the binaries directly, for example through tides or shocks. If radius only stands in for size, encounters inside the GC are enough, and the galaxy matters only because it sets how large its GCs can grow.

Two obstacles have stood in the way. The first is size. In a companion paper (\citealt{PaperI}, hereafter Paper~I), we showed that the standard catalogs overestimate GC sizes near galaxy centers. The corrected sizes grow outward as $\rh\propto\Rg^{0.15}$, about twice as steeply as in the catalogs. The second is X-ray completeness: a source lost in the glare of the galaxy center looks like a GC without one. Here we use the corrected sizes, and measure the X-rays at every GC, whether or not a source is detected there. We ask whether a radial trend exists when no source is missed, and whether the true size gradient accounts for it.

\begin{figure}[tb]
\centering
\includegraphics[width=\textwidth]{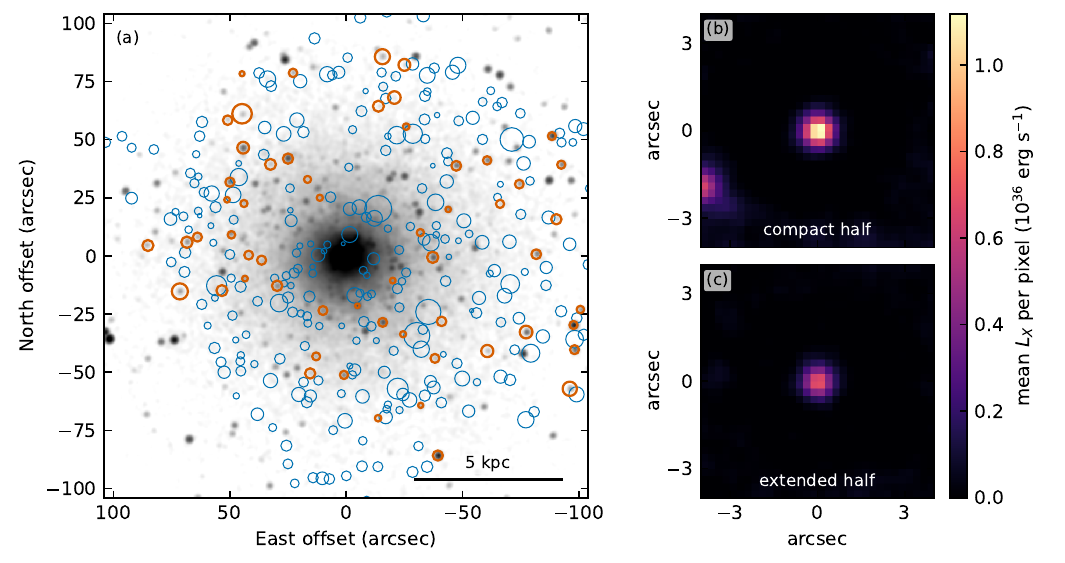}
\caption{Compact GCs emit more X-rays. (a) \textit{Chandra} 0.5--7\,keV image of NGC~4649 with the 341 globular clusters used here. The size of each circle is proportional to the half-light radius of the GC. Thick orange circles mark GCs with an X-ray excess above $3\sigma$. The extended glow is hot gas, which hides faint sources near the center. (b) Mean X-ray image of the more compact GC in 1992 pairs from all galaxies; the two GCs of a pair are neighbors in luminosity among the GCs of the same galaxy and color class. This pairing uses nearly all GCs, unlike the stricter one of Table~\ref{tab:pairs}. (c) The same for the more extended GC of each pair. The compact GCs are brighter on average by a factor of about 1.5, and 261 of them have an individual source against 176 of the extended ones. See Section~\ref{sec:pairs}.}
\label{fig:image}
\end{figure}

\section{Data} \label{sec:data}

\subsection{Globular clusters} \label{sec:gcs}

Our GCs come from the \textit{Hubble Space Telescope} (HST) surveys of the Virgo and Fornax galaxy clusters \citep{Jordan2009,Jordan2015}, which also give their luminosities and $g-z$ colors. As in Paper~I, we take objects with a probability of at least 0.9 of being a GC, $z_{850}<23$, and $\Rg>5\arcsec$, where $\Rg$ is the projected distance from the center of the galaxy.

The sizes are from Paper~I, where we fitted \citet{King1962} models to the individual F850LP exposures. The library point-spread function \citep[PSF;][]{Anderson2006} was corrected with stars from the \textit{Gaia} catalog \citep{Gaia2023}. The remaining systematic error is about 1\% of a typical GC size, and the random error is 3\%--11\%, larger for fainter GCs. Appendix~\ref{sec:appsize} gives the details.

We use distances of 16.5\,Mpc for Virgo and 20.0\,Mpc for Fornax \citep{Blakeslee2009}. NGC~4365 lies behind Virgo, at 23\,Mpc. Because we compare GCs only within the same galaxy, this has a negligible effect on our results.

\subsection{X-ray photometry} \label{sec:xray}

We use the 17 galaxies in which at least three GCs match a source in the \textit{Chandra} Source Catalog \citep[release 2.1;][]{Evans2024} above the detection limit of the galaxy. This favors galaxies rich in LMXBs, but it does not depend on where in a galaxy the LMXBs are. The data are 114 ACIS pointings with a total exposure of 4.65\,Ms (Table~\ref{tab:gal}). We reprocessed them with CIAO~4.17 \citep{Fruscione2006}, registered each observation to the GC positions, and made exposure maps at 0.5--7\,keV for a power law with photon index 1.7 and $N_{\rm H}=2\times10^{20}\,{\rm cm^{-2}}$.

At each GC we count the photons in a circle with 0.6 times the radius that encloses 90\% of the light of a point source, and at least 0.6\arcsec. This holds 78\% of the flux. The aperture is small because hot gas near galaxy centers, above all in M87, contaminates larger ones. The local background comes from a ring at 1.3--2.3 times the 90\% radius, with catalogued sources masked. Counts from all observations of a galaxy are summed.

Where the hot gas is steeply peaked, a ring does not give the exact background at its center. We measured the difference at empty positions with the same radii as the GCs, in six bins of radius per galaxy, and corrected for it. The correction is at most 8\%, near the centers, and has little effect on our results (Section~\ref{sec:fits}). For the few GCs with no photons in the ring we use a minimum background of 0.02 counts; other choices give the same exponents.

GCs can be so close together that the light of one LMXB enters the aperture of its neighbor. We therefore drop GCs with another GC within 2\arcsec, and GCs with a catalogued X-ray source 1--3\arcsec\ away. The second cut applies whether or not the GC has a source of its own; otherwise it would create a false radial trend. This leaves 3999 GCs, 440 of which have an X-ray excess above $3\sigma$. Appendix~\ref{sec:apptab} describes the measurements.

\begin{table}[tb]
\centering
\caption{Galaxies and X-ray data (Section~\ref{sec:data}).}\label{tab:gal}
\footnotesize\setlength{\tabcolsep}{3.2pt}
\begin{tabular}{llcccc}
\toprule
Galaxy & Catalog & $N_{\rm GC}$ & $N_{\rm obs}$ & Exposure & $L_{3\sigma}$ \\
& name &  &  & (ks) & ($10^{37}\,\ergs$) \\
\midrule
NGC 1399 & FCC 213 & 429 & 8 & 293 & 3.0 \\
NGC 1380 & FCC 167 & 187 & 1 & 42 & 9.7 \\
NGC 1316 & FCC 21 & 161 & 6 & 235 & 3.0 \\
NGC 1387 & FCC 184 & 151 & 1 & 46 & 12.8 \\
NGC 1404 & FCC 219 & 151 & 11 & 513 & 2.0 \\
NGC 1427 & FCC 276 & 140 & 1 & 52 & 7.5 \\
NGC 4486 (M87) & VCC 1316 & 665 & 22 & 1043 & 3.2 \\
NGC 4649 (M60) & VCC 1978 & 341 & 6 & 311 & 1.3 \\
NGC 4472 (M49) & VCC 1226 & 324 & 5 & 389 & 1.5 \\
NGC 4365 & VCC 731 & 284 & 6 & 198 & 1.4 \\
NGC 4374 (M84) & VCC 763 & 227 & 30 & 934 & 0.7 \\
NGC 4552 (M89) & VCC 1632 & 214 & 4 & 204 & 1.6 \\
NGC 4382 (M85) & VCC 798 & 192 & 8 & 269 & 1.8 \\
NGC 4621 (M59) & VCC 1903 & 173 & 1 & 25 & 9.3 \\
NGC 4406 (M86) & VCC 881 & 168 & 2 & 35 & 12.0 \\
NGC 4526 & VCC 1535 & 123 & 1 & 44 & 5.8 \\
NGC 4564 & VCC 1664 & 69 & 1 & 18 & 14.0 \\
\bottomrule
\end{tabular}

\smallskip
\begin{minipage}{0.95\textwidth}\footnotesize $N_{\rm GC}$ is the number of GCs used. $L_{3\sigma}$ is the 0.5--7\,keV luminosity of a $3\sigma$ source at the position of the median GC. For NGC~4365 it assumes the Virgo distance and is a factor of 2 higher at 23\,Mpc.\end{minipage}
\end{table}

\section{Counting LMXBs without detecting them} \label{sec:model}

We assume that the number of LMXBs above $2\times10^{37}\,\ergs$ in a GC follows a Poisson distribution with mean
\begin{equation}
\lambda = A_{\rm gal}\,L_z^{\,b}\,10^{\,d(g-z)}\,\rh^{\,e}\,\Rg^{\,k},
\label{eq:lam}
\end{equation}
where $L_z$ is the luminosity of the GC and stands in for its mass. The exponent $k$ measures any effect of radius that the other terms do not explain. Each galaxy has its own normalization $A_{\rm gal}$, so differences between galaxies in depth, distance or LMXB population do not enter the exponents.

For a GC with $C$ counts, expected background $B$, and $s$ counts per unit luminosity, the likelihood is
\begin{equation}
P=e^{-\Lambda}\,\mathcal{P}(C|B)+(1-e^{-\Lambda})\int\!\phi(L)\,\mathcal{P}(C|B+sL)\,dL,
\label{eq:like}
\end{equation}
where $\mathcal{P}$ is the Poisson probability. The first term is a GC without an LMXB, and the second a GC with at least one, where $\phi(L)$ is the distribution of their total luminosity. A bright source contributes almost as a detection, and a GC in a bright region contributes little, but neither is wrongly counted as empty.

For $\phi(L)$ we use a broken power law above $2\times10^{37}\,\ergs$, and fit its shape together with the exponents. Its two slopes and the logarithm of the break have broad Gaussian priors, $1.3\pm0.5$, $2.2\pm0.5$ and $38.3\pm0.4$, and the $\ln A_{\rm gal}$ are drawn from a common distribution of width 3. The exponents have no prior. The best fit has slopes of 1.75 and 2.45 and a break at $2.5\times10^{38}\,\ergs$.

The total rate is $\Lambda=\lambda+\lambda_c$, where $\lambda_c$ accounts for unrelated sources in the aperture, both field LMXBs and background galaxies. We measured it with the same likelihood at five random positions per GC, at the same radii and away from GCs, with one normalization for each galaxy and a common power law in $\Rg$. Here the luminosity function was fixed, with slopes of 1.3 and 2.0 and a break at $\log L=38.2$. The best fit has 628 GCs with an LMXB and 65 chance sources. Using the luminosity function of the GCs for the chance sources instead changes $k$ by 0.03, which we take as its systematic error.

Equation~(\ref{eq:like}) uses whether a GC hosts any LMXB, and not how many. We also fitted the full Poisson form, in which a GC holds any number of LMXBs. The radial trend is then weaker, $k=-0.20\pm0.07$ without size and $+0.08\pm0.08$ with it, but size changes it by the same amount as in our standard fit. This form fits better ($\Delta\ln\mathcal{L}=16$), but only with a luminosity function that rises very steeply just above our limit, with a slope of 3.2. That may stand for the light of sources below the limit, so we do not use it as our standard. The simulations of Section~\ref{sec:tests}, in which a GC can receive several LMXBs, show that Equation~(\ref{eq:like}) recovers the exponents.

\section{Results} \label{sec:results}

\begin{table}[tb]
\centering
\caption{Dependence of the number of LMXBs per GC on GC properties (Section~\ref{sec:fits}).}\label{tab:fits}
\footnotesize\setlength{\tabcolsep}{3.2pt}
\begin{tabular}{lccccccc}
\toprule
&  &  & Radial exponent $k$, & \multicolumn{4}{c}{Fit with size} \\
\cmidrule(lr){5-8}Sample & $N_{\rm GC}$ & Hosts & size ignored & Luminosity $b$ & Color $d$ & Size $e$ & Radius $k$ \\
\midrule
All GCs & 3999 & 628 & $-0.28\pm0.08$ & $1.17\pm0.06$ & $0.95\pm0.11$ & $-1.83\pm0.17$ & $+0.01\pm0.09$ \\
Published catalog sizes & 3999 & 626 & $-0.28\pm0.08$ & $1.11\pm0.06$ & $0.91\pm0.11$ & $-1.88\pm0.18$ & $-0.14\pm0.09$ \\
1.2--7\,keV & 3999 & 663 & $-0.34\pm0.08$ & $1.15\pm0.06$ & $0.94\pm0.11$ & $-1.84\pm0.17$ & $-0.06\pm0.09$ \\
$\Rg>20\arcsec$ & 3731 & 574 & $-0.35\pm0.11$ & $1.18\pm0.06$ & $0.96\pm0.11$ & $-1.83\pm0.18$ & $-0.05\pm0.11$ \\
Without gas-rich giants & 1845 & 241 & $-0.29\pm0.12$ & $1.13\pm0.09$ & $0.70\pm0.17$ & $-1.62\pm0.25$ & $+0.05\pm0.13$ \\
Fornax & 1219 & 200 & $-0.36\pm0.14$ & $1.26\pm0.12$ & $1.06\pm0.21$ & $-1.95\pm0.33$ & $-0.12\pm0.16$ \\
Virgo & 2780 & 427 & $-0.23\pm0.10$ & $1.14\pm0.07$ & $0.92\pm0.13$ & $-1.80\pm0.20$ & $+0.08\pm0.11$ \\
Red, $g-z\geq1.2$ & 2076 & 461 & $-0.34\pm0.09$ & $1.28\pm0.08$ & $1.02\pm0.22$ & $-1.99\pm0.21$ & $-0.01\pm0.10$ \\
Blue, $g-z<1.2$ & 1923 & 170 & $-0.21\pm0.17$ & $0.98\pm0.12$ & $0.61\pm0.40$ & $-1.56\pm0.33$ & $-0.01\pm0.18$ \\
$L_X>5\times10^{37}\,\ergs$ & 3999 & 471 & $-0.20\pm0.09$ & $1.23\pm0.07$ & $0.88\pm0.12$ & $-1.91\pm0.18$ & $+0.12\pm0.10$ \\
$L_X>10^{38}\,\ergs$ & 3999 & 356 & $-0.11\pm0.10$ & $1.27\pm0.07$ & $0.81\pm0.13$ & $-1.91\pm0.21$ & $+0.19\pm0.10$ \\
$L_X>2\times10^{38}\,\ergs$ & 3999 & 257 & $-0.09\pm0.11$ & $1.27\pm0.08$ & $0.85\pm0.15$ & $-1.97\pm0.24$ & $+0.23\pm0.12$ \\
\bottomrule
\end{tabular}

\smallskip
\begin{minipage}{0.95\textwidth}\footnotesize Exponents of Equation~(\ref{eq:lam}). Hosts is the number of GCs with an LMXB in the best fit; it includes sources too faint to detect one by one. The gas-rich giants are M87, M49, M84, M60, M86 and NGC~1399. The samples above different $L_X$ overlap and are not independent. Statistical errors only; see Section~\ref{sec:tests} for the systematic error on $e$.\end{minipage}
\end{table}

\subsection{Size explains the average radial trend} \label{sec:fits}

If size is ignored, GCs of the same luminosity and color host fewer LMXBs farther out, with $k=-0.28\pm0.08$ (Table~\ref{tab:fits}). A GC at 1\,kpc has about twice as many as one at 10\,kpc.

\begin{figure}[tb]
\centering
\includegraphics[width=\textwidth]{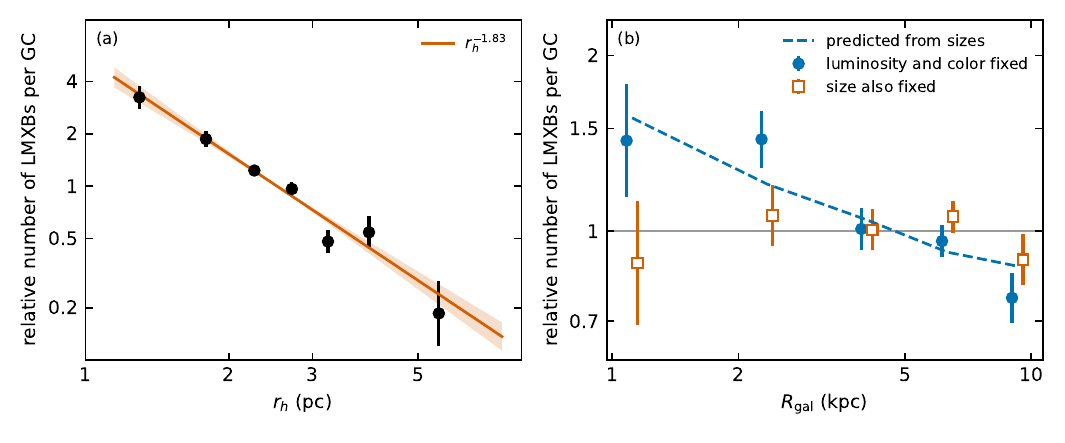}
\caption{The radial trend in X-ray binaries is the size trend of the GCs. (a) Number of LMXBs per GC against half-light radius, for GCs of the same luminosity, color and galactocentric radius. The line is the fitted power law, with its $1\sigma$ range shaded. (b) The same against galactocentric radius. For GCs of the same luminosity and color (filled circles), the number falls outward, as predicted from the measured GC sizes alone (dashed line). When GCs of the same size are compared (open squares), no trend is left. Values are relative to the average GC. See Section~\ref{sec:fits}.}
\label{fig:rates}
\end{figure}

Size has a much stronger effect. Including it improves the log-likelihood by 64, with an exponent $e=-1.83\pm0.17$. The relation is close to a single power law, along which the number of LMXBs falls by more than a factor of ten (Figure~\ref{fig:rates}a). The exponents for luminosity, color and size agree with those of \citet{Sivakoff2007}, which came from detected sources, catalog sizes, and partly the same galaxies.

With size in the fit, the average radial trend disappears: $k=+0.01\pm0.09$. This is our main result. It is also what the size gradient predicts. In this sample $\rh\propto\Rg^{0.148\pm0.009}$, so size alone should give a radial slope of $-1.83\times0.148=-0.27$, close to the observed $-0.28$. The prediction follows the trend bin by bin (Figure~\ref{fig:rates}b). Luminous and faint GCs may differ from this average, as we discuss in Section~\ref{sec:tests}.

The result does not depend on a particular part of the sample (Table~\ref{tab:fits}). It holds in Virgo and in Fornax, for red and for blue GCs, in a harder band where hot gas is fainter, outside the central 20\arcsec, and without the six giants that have most of the gas. It also holds without the galaxies that have few LMXBs, without the background correction, with a stricter selection of GCs, and with a curved dependence on luminosity, color or size; $k$ then stays between 0.01 and 0.06. Fitted one by one, all 17 galaxies are consistent with a single radial exponent, both without size ($\chi^2=9.4$ for 16 degrees of freedom) and with it ($\chi^2=13.1$).

With the published catalog sizes, about half of the radial trend remains, as expected if those sizes hide part of the gradient, but the remainder is not significant. The LMXBs alone do not tell us which set of sizes is better ($\Delta\ln\mathcal{L}=1.5$). The case for the corrected ones rests on the tests in Paper~I.

\subsection{Matched pairs of globular clusters} \label{sec:pairs}

The result can also be seen without a model for the X-ray luminosities. In each galaxy we paired GCs from the inner and the outer half that match in luminosity and color, and counted how many have an individual X-ray excess above $3\sigma$ (Table~\ref{tab:pairs}). More of the inner GCs have a source ($p=0.003$). When we also require the same size, the excess is gone. This smaller sample would not be proof by itself: by chance alone, its ratio would be at least as low about one time in twelve.

A stronger test uses the 237 pairs in which only one GC has a source, and asks what makes it that one. We fit the probability with the differences in radius, size, luminosity and color. Without size, the radial exponent is $-0.34\pm0.14$; with it, $0.00\pm0.16$. The size exponent is $-2.2\pm0.5$. The pairs thus agree with the full fit, with larger errors. They do not correct for missed or chance sources, but the simulated images of Section~\ref{sec:tests} show that this hardly biases the exponents, and that the pair counts are as expected if size is the only cause.

The reverse test shows how strong the effect of size is. Among pairs matched in luminosity, color and radius, 43 of the compact GCs have a source but only 16 of the extended ones.

\begin{table}[tb]
\centering
\caption{GCs with an X-ray source in matched pairs (Section~\ref{sec:pairs}).}\label{tab:pairs}
\footnotesize\setlength{\tabcolsep}{3.2pt}
\begin{tabular}{lcccc}
\toprule
Comparison & Pairs & \multicolumn{2}{c}{With source} & $p$ \\
\midrule
\multicolumn{5}{c}{Inner against outer (median 3.7--4.1 and 7.5--7.8\,kpc)} \\
Same $L_z$, color & 1580 & 186 & 139 & 0.003 \\
Same $L_z$, color, size & 512 & 59 & 57 & 0.92 \\
\midrule
\multicolumn{5}{c}{Compact against extended (median 2.1 and 3.1\,pc)} \\
Same $L_z$, color & 809 & 79 & 33 & $9\times10^{-7}$ \\
Same $L_z$, color, radius & 445 & 43 & 16 & $7\times10^{-5}$ \\
\bottomrule
\end{tabular}

\smallskip
\begin{minipage}{0.95\textwidth}\footnotesize Pairs are formed within a galaxy between the lower and upper half in radius or size. Typical tolerances are 0.15\,dex in luminosity, 0.12\,mag in color, 0.06\,dex in size and 0.2\,dex in radius. $p$ is the two-sided binomial probability from pairs in which only one GC has a source.\end{minipage}
\end{table}

\subsection{The collision rate and the GC model} \label{sec:gamma}

For GCs of similar structure, the rate of close encounters scales as $\Gh\propto M^{1.5}\rh^{-2.5}$ \citep{Verbunt1987,Pooley2003}. We replaced luminosity and size in Equation~(\ref{eq:lam}) by this single quantity, taking the mass proportional to $L_z$. The fit is just as good, with one parameter fewer (Table~\ref{tab:phys}), and gives
\begin{equation}
\lambda \propto \Gh^{\,0.77\pm0.04}\,10^{\,(0.94\pm0.11)(g-z)}.
\end{equation}
The mean density and the square of the velocity dispersion, $\propto M/\rh$, both do worse. In this description, massive GCs host more LMXBs because more encounters happen in them.

This result depends on how the sizes are measured. The images cover the inner part of each GC, and a model must supply the light farther out. Our standard sizes use \citet{King1962} models with a concentration of 30. A concentration of 100 fits the images about equally well, and 10 fits worse. We repeated our fits with these sizes, with the best of the three models for each GC, and with two other fitting windows (Table~\ref{tab:conc}).

The radial exponent hardly changes. The size exponent does, from $-2.2$ to $-1.3$, because a more extended model stretches the range of sizes. The collision rate remains as good as mass and size separately, or nearly so, in all cases except a concentration of 100, where $M/\rh$ fits better. The collision rate is therefore a good description of the LMXB numbers, but our data do not prove that it is the only one. In every case, the number of LMXBs rises more slowly than $\Gh$.

\begin{table}[tb]
\centering
\caption{Which GC property describes the number of LMXBs best, for our standard sizes (Section~\ref{sec:gamma}).}\label{tab:phys}
\footnotesize\setlength{\tabcolsep}{3.2pt}
\begin{tabular}{lcc}
\toprule
Quantities in the fit, besides color & Exponent & $\Delta\ln\mathcal{L}$ \\
\midrule
$L_z$ and $\rh$ & $1.17$, $-1.82$ & 0 \\
Collision rate, $L_z^{1.5}\rh^{-2.5}$ & $0.77\pm0.04$ & $-0.4$ \\
$L_z/\rh$ & $1.18\pm0.06$ & $-9.6$ \\
Mean density, $L_z/\rh^{3}$ & $0.82\pm0.05$ & $-40.3$ \\
$L_z$ only & $0.93\pm0.05$ & $-69.5$ \\
\bottomrule
\end{tabular}

\smallskip
\begin{minipage}{0.95\textwidth}\footnotesize Radius is not included in these fits. $\Delta\ln\mathcal{L}$ is relative to the first row, which has one parameter more than the others.\end{minipage}
\end{table}

\begin{table}[tb]
\centering
\caption{Results for different ways to measure the GC sizes (Section~\ref{sec:gamma}).}\label{tab:conc}
\footnotesize\setlength{\tabcolsep}{3.2pt}
\begin{tabular}{lccccc}
\toprule
& Radial exponent $k$, & Size & Collision-rate & \multicolumn{2}{c}{$\Delta\ln\mathcal{L}$} \\
\cmidrule(lr){5-6}Size measurement & with size & exponent $e$ & exponent & $L_z^{1.5}\rh^{-2.5}$ & $L_z/\rh$ \\
\midrule
Concentration 30 (standard) & $+0.01\pm0.09$ & $-1.83\pm0.17$ & $0.77\pm0.04$ & $-0.4$ & $-9.6$ \\
Concentration 10 & $+0.05\pm0.09$ & $-2.22\pm0.20$ & $0.82\pm0.04$ & $-0.3$ & $-15.7$ \\
Concentration 100 & $-0.04\pm0.09$ & $-1.27\pm0.12$ & $0.66\pm0.04$ & $-10.4$ & $-1.2$ \\
Best of the three & $-0.07\pm0.09$ & $-1.57\pm0.15$ & $0.72\pm0.04$ & $-1.9$ & $-6.2$ \\
Window 0.2\arcsec & $-0.02\pm0.09$ & $-1.93\pm0.18$ & $0.78\pm0.04$ & $0.0$ & $-12.6$ \\
Window 0.6\arcsec & $+0.01\pm0.09$ & $-1.63\pm0.17$ & $0.75\pm0.04$ & $-2.4$ & $-5.2$ \\
\bottomrule
\end{tabular}

\smallskip
\begin{minipage}{0.95\textwidth}\footnotesize Without size in the fit, $k$ is $-0.28$ or $-0.29$ in all cases. $\Delta\ln\mathcal{L}$ is relative to a fit with separate exponents for $L_z$ and $\rh$, which has one parameter more. The standard window has a half-width of 0.35\arcsec\ and is used with all concentrations; the two other windows use a concentration of 30.\end{minipage}
\end{table}

\section{Can the method be trusted?} \label{sec:tests}

\begin{figure}[tb]
\centering
\includegraphics[width=\textwidth]{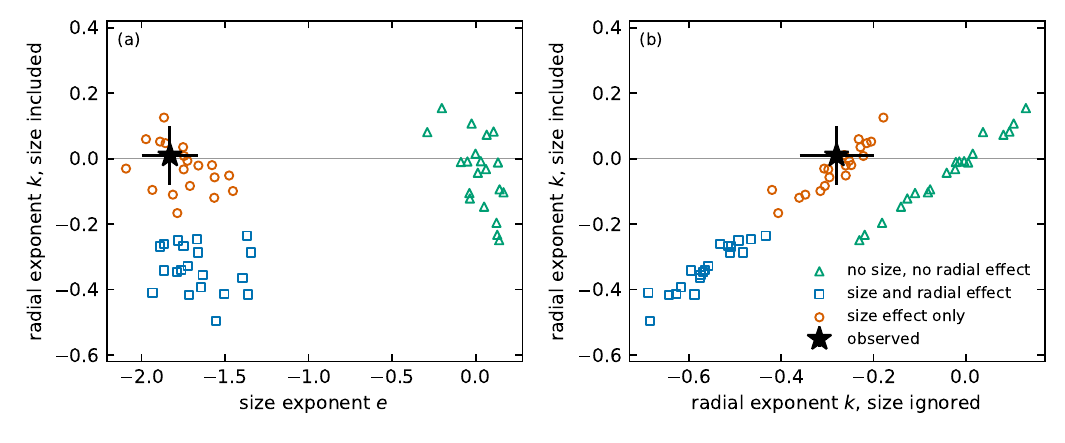}
\caption{Simulated X-ray images recover what we put in. Each open symbol is one set of simulated images, analyzed like the real data. LMXBs were added with no dependence on size or radius (triangles), with a dependence on size only (circles), or on both (squares). (a) Fitted exponents of size and radius. (b) Radial exponent with and without size in the fit. The observed values (stars, with $1\sigma$ errors) lie among the simulations in which size is the only cause. See Section~\ref{sec:tests}.}
\label{fig:test}
\end{figure}

\textit{Simulated images.} The main risk is that sources are lost in the bright centers. We tested this by adding artificial LMXBs to the real images. Each real GC was given a counterpart at the same radius but at a random angle, and its photons were drawn from ray-traced PSFs \citep[MARX;][]{Davis2012} with realistic position errors. We made 20 sets for each of three cases and repeated the full analysis (Figure~\ref{fig:test}). In all three, the input exponents are recovered to within 0.06. With a dependence on size only, the images give the observed radial slope when size is ignored, and none when it is included. A true effect of radius would have been seen. The images also show why the trend was hard to find: detections alone would miss more than twice as many sources near the centers as farther out, which weakens a trend of only a factor of two.

\textit{The size exponent.} Two effects bias $e$, in opposite directions. LMXBs below our luminosity limit add light, mostly in compact GCs, which makes the fit too steep by about 0.15. Random errors in the sizes make it too shallow, by about 0.2--0.3. The two nearly cancel, and for our standard GC model we adopt $e=-1.8\pm0.2$ (statistical) $\pm0.2$ (systematic). The choice of the GC model matters more (Table~\ref{tab:conc}). The size errors change $k$ and the exponent of $\Gh$ by less than their statistical errors.

\textit{Bright and faint LMXBs.} The size dependence is the same at all X-ray luminosities, but LMXBs above $10^{38}\,\ergs$ do not show the radial trend by themselves (Table~\ref{tab:fits}). They differ from simulations with only the size effect by less than $2\sigma$, so they are consistent with our picture, but the trend rests on the fainter ones. Separate radial exponents for LMXBs below and above $10^{38}\,\ergs$, with size included, are both consistent with zero. Compared with simulations that include sources below our limit, however, the faint LMXBs are more concentrated toward the centers, by about $3\sigma$. We found this only after examining several subsamples, so we do not claim it.

\textit{Luminous and faint GCs.} The zero could also be an average over different kinds of GCs. We therefore allowed separate rates and radial exponents for GCs brighter and fainter than $z_{850}=21.5$. With size included they are $+0.23\pm0.12$ and $-0.26\pm0.12$; with size ignored, $-0.03\pm0.11$ and $-0.55\pm0.11$. The size gradient alone would make the last two equal. The radial trend in our sample therefore comes mostly from the faint GCs, and size accounts for about half of their trend.

As a test, we added the product of GC luminosity and radius to the fit. Its coefficient differs from zero by $3\sigma$ ($0.59\pm0.20$), and by about $4\sigma$ outside the central 20\arcsec. We do not find a cause for this in the method. None of 40 sets of simulated images without such an effect gives a value as large, and it remains with other GC models, with the catalog sizes, in the harder band, and with the higher chance rate of Section~\ref{sec:model}. It was, however, one of four such products that we tried, and the other three are not significant. We therefore treat it as a $3\sigma$ indication. If it is real, position has some effect beyond size, in opposite directions for luminous and faint GCs, and our result describes their average.

\section{Discussion} \label{sec:disc}

\subsection{How a galaxy shapes its GC X-ray binaries}

The chain of cause is short. The tide of the galaxy is stronger near its center, and GCs there are smaller \citep{Gieles2011,Webb2016}. In smaller GCs of the same mass, the stellar encounter rate is higher, and more LMXBs form. For the average GC of a given mass and color, we see no other mark of the galaxy: a direct effect of radius is limited to $|k|\lesssim0.2$ at 95\% confidence, or a factor of 1.6 between 1 and 10\,kpc. This limit does not apply to the brightest LMXBs, or to luminous and faint GCs separately (Section~\ref{sec:tests}). The masses and metallicities of the GCs also vary within a galaxy, but they contribute little to the radial trend.

This reconciles earlier results that seemed to disagree. \citet{Kim2006} were right that inner GCs host more LMXBs, and right to suspect their sizes. \citet{Kundu2007} and \citet{Sivakoff2007} were right that radius has little effect of its own. The trend is only a factor of two, and it is easily lost when faint sources near the center are missed. The decline that \citet{Riccio2022} found for red GCs in Fornax has the same sign as ours. Their GCs reach far beyond our fields, so this can be tested with sizes from \textit{Euclid}. \citet{Paolillo2011} argued from NGC~1399 that the host galaxy does not affect LMXB formation. We find no direct effect either, on average, but an indirect one through size.

\subsection{Is the half-light radius good enough?}

Encounters happen mostly in the core, which cannot be resolved at these distances. This is a long-standing objection to the use of $\Gh$ \citep{Kundu2007}. For a range of \citet{King1966} models, \citet{Maccarone2011} found that $\Gh$ follows the full collision rate only slightly better than the luminosity of the GC does.

The Milky Way shows the problem. For 89 massive GCs with parameters from \citet{Baumgardt2018}, the rate computed from the core follows $\Gh$ on average, but with a scatter of 0.7\,dex. The half-light radius cannot tell which individual GC has a high collision rate. It can still rank thousands of GCs statistically, and that is how we use it. In our data $\Gh$ describes the number of LMXBs far better than luminosity alone, whatever model is used for the sizes, so it must carry real information on the encounters.

In M31, where cores are resolved, we compared the two rates directly in 112 old GCs (Appendix~\ref{sec:appm31}). The probability of hosting an X-ray source scales as $\Gh^{0.80\pm0.21}$, consistent with Virgo and Fornax, although the sources are much fainter. Adding the core rate does not improve the prediction. \citet{Agar2013} found the core rate to be the better predictor, in a sample whose selection they described as biased. With only 22 hosts, our sample cannot decide this.

The scatter between $\Gh$ and the true rate does not threaten our main result, unless it changes with radius inside a galaxy. If inner GCs were also more concentrated at a given $\rh$, part of the effect that we assign to size would belong to the core. Inner GCs would still host more LMXBs because of their structure.

\subsection{Fewer LMXBs than encounters, and the role of metals}

The number of LMXBs grows more slowly than $\Gh$. \citet{Maccarone2011} showed that this is expected even if LMXBs form in strict proportion to the true collision rate, because of the way that rate is related to $\Gh$, and because of measurement errors. We cannot confirm this: the size errors have little effect, and in the Milky Way the core rate rises faster than $\Gh$, not more slowly. Either the formation of LMXBs is less efficient in the densest GCs, or $\Gh$ is too coarse for this question.

A comparison with theory points to a different gap. We fitted the number of accreting neutron stars in 79 of the simulated GCs of \citet{Kremer2020} with a power law in $\Gh$ and metallicity. The dependence on $\Gh$ is steeper than in our data, but only by about $2\sigma$. The dependence on metals has the opposite sign: the models make more accreting neutron stars in metal-poor GCs, whereas we find about three times more LMXBs in GCs redder by 0.5\,mag. The models count all accreting systems, while we see only bright ones. Metals may therefore act on how long and how brightly a binary shines, or they may favor the formation of the bright systems. \citet{Ivanova2012} proposed the second: metal-rich GCs contain more red giants, and more massive ones, which seed bright LMXBs.

Black holes may also play a part. In simulations, GCs that keep many black holes avoid core collapse \citep{Kremer2019}, and they contain fewer millisecond pulsars, the descendants of LMXBs \citep{Ye2019}. Some of the dependence on size could therefore reflect how many black holes a GC has kept. Our data cannot separate this from the encounter rate, but it would also act through the structure of the GC, and not directly through its position in the galaxy.

\subsection{Limitations}

We use luminosity in place of mass; if the mass-to-light ratio changes with color, this enters the color exponent. Radii are projected, so the true radial trends are steeper than those we measure. Our fields end near 10--15\,kpc, and we cannot say what happens in the outer halo. The sizes come from one method, tested in several ways (Appendix~\ref{sec:appsize}).

\section{Conclusions} \label{sec:conc}

\begin{enumerate}
\item At fixed luminosity and color, inner globular clusters in Virgo and Fornax host more LMXBs than outer ones, by a factor of two from 1 to 10\,kpc. LMXBs above $10^{38}\,\ergs$ do not show this trend by themselves.
\item Size accounts for this trend on average. GCs grow outward, and compact GCs host more LMXBs. With size in the fit, the radial exponent is $0.01\pm0.09$, and it stays near zero for every GC model that we tried. There is a $3\sigma$ indication that this zero averages over a rise outward for luminous GCs and a fall for faint ones, which size does not explain.
\item The stellar collision rate describes the number of LMXBs as well as mass and size separately, with $N\propto\Gh^{0.77\pm0.04}$ for our standard sizes. One of the other GC models prefers $M/\rh$. M31 gives a consistent exponent for $\Gh$, with a larger error.
\item At a given mass and color, the host galaxy acts on its GC X-ray binaries mainly through the sizes of the GCs.
\end{enumerate}

\textit{Euclid} will measure GC sizes from galaxy cores into intracluster space. If our result holds beyond the radii studied here, a GC far from any galaxy should host as many X-ray binaries as one of the same mass, size and color near the center.

\section*{Acknowledgments}
This research has made use of data obtained from the Chandra Data Archive and the Chandra Source Catalog, and software provided by the Chandra X-ray Center (CXC). It is based on observations made with the NASA/ESA Hubble Space Telescope, obtained from MAST at the Space Telescope Science Institute, on data from the ESA mission Gaia, and on observations obtained with XMM-Newton. This research has made use of the VizieR catalogue access tool, CDS, Strasbourg, France.

\medskip
\noindent\textit{Facilities:} CXO (ACIS), HST (ACS/WFC), XMM, Gaia.

\noindent\textit{Software:} CIAO \citep{Fruscione2006}, MARX \citep{Davis2012}, Astropy \citep{Astropy2022}, SciPy \citep{Virtanen2020}, NumPy \citep{Harris2020}, Matplotlib \citep{Hunter2007}.

\section*{Tool Use}
The measurements and figures were made with the software listed above. We used the AI assistant Claude (Anthropic), under the direction of the authors, to write and run analysis code, to make the figures, to search the literature and check the references, and to draft and edit the text. The authors take full responsibility for the content of this paper.

\bibliographystyle{plainnat}
\bibliography{refs}

\appendix
\setcounter{table}{0}
\setcounter{figure}{0}
\renewcommand{\thetable}{A\arabic{table}}
\renewcommand{\thefigure}{A\arabic{figure}}
\renewcommand{\theHtable}{A\arabic{table}}
\renewcommand{\theHfigure}{A\arabic{figure}}
\section{Globular cluster sizes} \label{sec:appsize}

This appendix summarizes the size measurement of Paper~I. Each GC was observed with ACS/WFC in two F850LP exposures of about 560\,s. We fitted a \citet{King1962} model with concentration 30, convolved with the PSF, directly to the pixels of the individual exposures, with a free local background and a window of half-width 0.35\arcsec.

The main uncertainty is the PSF, because the half-light radius of a typical GC (0.028\arcsec, 2--3\,pc) is smaller than a pixel (0.05\arcsec). The library PSF is slightly too broad and was corrected with 241 stars from \textit{Gaia} in the same exposures. On stars in galaxies that were not used for the correction, the remaining error is about 0.0003\arcsec\ or less, with no significant trend with radius. Near galaxy centers, 6502 artificial GCs placed next to real ones were recovered with a median error of at most 0.0005\arcsec\ at all radii. The random error, from the two exposures of each GC, grows from 0.0008\arcsec\ at $z_{850}=19$ to 0.0030\arcsec\ at $z_{850}=22.7$.

Two independent data sets confirm the size gradient: \textit{Euclid} images of Fornax, with a slope of $0.164\pm0.030$ against $0.144\pm0.014$ with HST, and deeper HST images of M87 in two other filters. Other concentrations and windows change the mean slope from 0.149 to between 0.13 and 0.19. A steeper gradient goes with a weaker dependence of the LMXBs on size (Table~\ref{tab:conc}), so the predicted radial slope of the LMXBs changes only between $-0.24$ and $-0.31$.

\section{Globular cluster data} \label{sec:apptab}

Table~\ref{tab:gc} shows the measurements that we made for each of the 3999 GCs. Equations (\ref{eq:lam}) and (\ref{eq:like}) can be fitted to the full table directly.

\begin{table}[tb]
\centering
\caption{Example of the GC measurements (Appendix~\ref{sec:apptab}).}\label{tab:gc}
\footnotesize\setlength{\tabcolsep}{3.2pt}
\begin{tabular}{lcccccccccc}
\toprule
Galaxy & R.A. & Decl. & $z_{850}$ & $g-z$ & $\Rg$ & $\rh$ & $C$ & $B$ & $s$ & $\lambda_c$ \\
& (deg) & (deg) & (mag) & (mag) & (\arcsec) & (\arcsec) &  &  &  & \\
\midrule
FCC 167 & 54.11539 & $-34.97765$ & 22.99 & 1.18 & 6.1 & 0.0239 & 7 & 4.79 & 0.98 & 0.1631 \\
FCC 167 & 54.11313 & $-34.97477$ & 21.27 & 1.01 & 6.8 & 0.0269 & 2 & 3.40 & 0.97 & 0.1362 \\
FCC 167 & 54.11337 & $-34.97758$ & 20.68 & 0.96 & 7.1 & 0.0192 & 6 & 4.79 & 0.98 & 0.1260 \\
\bottomrule
\end{tabular}

\smallskip
\begin{minipage}{0.95\textwidth}\footnotesize $C$ is the number of counts at 0.5--7\,keV in the aperture, $B$ the expected background after the correction and with the minimum of Section~\ref{sec:xray}, $s$ the counts expected for $10^{37}\,\ergs$ at the distance of the galaxy cluster, and $\lambda_c$ the expected number of chance sources. Three GCs are shown as an example; the full table will be available with the published version.\end{minipage}
\end{table}

\section{Globular cluster cores in M31} \label{sec:appm31}

We took the old GCs of \citet{Caldwell2011}, with the masses and metallicities given there, that lie in the Panchromatic Hubble Andromeda Treasury \citep{Dalcanton2012}, and measured all 117 in the same way. For each we built a radial brightness profile in F475W and fitted a \citet{King1966} model convolved with an empirical PSF from 174 stars, which has a full width at half-maximum of 0.1\arcsec, or 0.4\,pc. The median core radius is 0.53\,pc. Five GCs without a metallicity were left out.

Simulated GCs, built star by star and placed in the real images, are recovered with a scatter of 0.06\,dex in the core collision rate and a negligible offset. The same fits in F814W give core rates that agree within a scatter of 0.13\,dex. Our core radii show no mean offset from published ones, but a scatter of 0.3--0.4\,dex.

X-ray sources come from \citet{Stiele2011} and \citet{Vulic2016}, matched within 5\arcsec\ and 2\arcsec. We modeled the probability that a GC hosts a source above $5\times10^{35}\,\ergs$ with a logistic regression on metallicity and on $\Gh$, the core rate $\rho_0^{1.5}r_c^2$ \citep{Verbunt1987}, or both. The two rates are closely correlated (coefficient 0.92). $\Gh$ predicts the hosts better than mass alone ($\Delta\ln\mathcal{L}=5.0$), the core rate alone does as well as $\Gh$ alone, and using both is not a significant improvement ($\Delta\ln\mathcal{L}=0.9$, $p=0.2$). We fixed the criterion for a detection of the core rate in advance, at $\Delta\ln\mathcal{L}>4.5$. In artificial samples with the core rate as the only cause, it was reached in at most one of five trials, so this sample is too small to decide.
\end{document}